\documentclass[pdflatex,sn-mathphys-num]{sn-jnl}

\usepackage{graphicx}%
\usepackage{multirow}%
\usepackage{amsmath,amssymb,amsfonts}%
\usepackage{amsthm}%
\usepackage{mathrsfs}%
\usepackage[title]{appendix}%
\usepackage{xcolor}%
\usepackage{textcomp}%
\usepackage{manyfoot}%
\usepackage{booktabs}%
\usepackage{algorithm}%
\usepackage{algorithmic}%
\usepackage{listings}%
\usepackage{braket}
\usepackage{subfigure}
\usepackage{qcircuit}

\newcommand{\figref}[1]{Fig.~\ref{#1}}

\newcommand{\algref}[1]{Algorithm~\ref{#1}}

\theoremstyle{thmstyleone}%
\newtheorem{theorem}{Theorem}
\theoremstyle{thmstyletwo}%

\theoremstyle{thmstylethree}%

\begin{document}

\title[Entanglement-aware Quantum States Preparation via Local-Unitary Normalization and Graph Search]{Entanglement-aware Quantum States Preparation via Local-Unitary Normalization and Graph Search}


\author[1]{\fnm{Yuanfeng} \sur{Wang}}\email{wangyuanfeng@quantumsc.cn}
\equalcont{These authors contributed equally to this work.}

\author[1]{\fnm{Qiang} \sur{Zheng}}\email{zhengqiang@mail.ustc.edu.cn}
\equalcont{These authors contributed equally to this work.}

\author[1]{\fnm{Yongzhen} \sur{Xu}}\email{xuyongzh@gmail.com}
\equalcont{These authors contributed equally to this work.}

\author[2]{\fnm{Zhaofeng} \sur{Su}}\email{zhaofsu@polyu.edu.hk}

\author[3]{\fnm{Keren} \sur{Li}}\email{likr@szu.edu.cn
}
\author[4,1]{\fnm{Qi} \sur{Qin}}\email{qiqin32@cityu.edu.hk}
\author*[5]{\fnm{Jiaxi} \sur{Zhang}}\email{zhangjiaxi@pku.edu.cn}
\author*[1]{\fnm{Shenggen} \sur{Zheng}}\email{zhengshenggen@quantumsc.cn}

\affil[1]{\orgname{Quantum Science Center of Guangdong-HongKong-Macao Greater Bay Area}, \orgaddress{\street{Binglang Street}, \city{Shenzhen}, \postcode{518045}, \state{Guangdong}, \country{China}}}

\affil[2]{\orgdiv{Research Institute of Quantum Technology}, \orgname{The Hong Kong Polytechnic University}, \orgaddress{\street{Hung Hom}, \city{Hong Kong}, \country{China}}}

\affil[3]{\orgdiv{College of Physics and Optoelectronic Engineering}, \orgname{Shenzhen University}, \orgaddress{\street{Street}, \city{Shenzhen}, \postcode{610101}, \state{Guangdong}, \country{China}}}

\affil[4]{\orgdiv{Department of Systems Engineering}, \orgname{City University of Hong Kong}, \orgaddress{\street{Tat Chee Avenue}, \city{Hong Kong}, \country{China}}}

\affil[5]{\orgdiv{School of Computer Science}, \orgname{Peking University}, \orgaddress{\street{Haidian District}, \city{Beijing}, \postcode{100871}, \country{China}}}

\abstract{
Quantum state preparation~(QSP) is a fundamental task in quantum computing and serves as a critical component in quantum algorithms, simulation, and benchmarking. Most existing QSP techniques synthesize target states directly from their amplitude representations, while largely overlooking the underlying entanglement structures. In this work, we exploit entanglement structure of the system and propose an efficient quantum state preparation framework for small-scale quantum states based on canonicalized local unitary standard forms.  Numerical evaluations on on Dicke state and random sparse state demonstrate that our method achieves significantly reduced CNOT gate count compared to state-of-the-art approaches like exact-CNOT synthesis and Continuous-time quantum walk based method.   Furthermore, we show that the circuit synthesized by our method reach theoretically optimal required number of CNOT gate for preparing certain Dicke states.
}




\maketitle
\section{Introduction}\label{sec:introduction}

Quantum state preparation~(QSP) aims to construct a quantum circuit that transforms an initial state (typically $\ket{0}^{\otimes n}$) into a target state $\ket{\psi}$. It is a fundamental task in quantum computing and quantum information, as it serves as the essential initial step for implementing a wide range of quantum algorithms \cite{ward2009preparation,montanaro2016quantum,xin2019preparation,biamonte2017quantum,qi2026quantum,xu2025provable} and quantum information processing protocols \cite{zhang2017quantum,qi2019implementation,dai2011integrated,ying2025passive}. 
Existing work \cite{knill1995approximation,2004PhysRevLett177902,2011PhysRevA032302,2022PhysRevLett129230504,2023tcadSunTYYZ23} has shown that preparing an arbitrary $n$-qubit quantum state requires either exponential circuit depth or demands an exponential number of ancillary qubits, posing a major bottleneck for scalability. 
In the NISQ era, the limited coherence times, imperfect gate fidelities, and restricted qubit connectivity of current quantum hardware impose stringent constraints on the depth and structure of executable quantum circuits. As gate errors accumulate with circuit depth, practical quantum algorithms therefore need to employ shallow, hardware-efficient circuit architectures \cite{preskill2018quantum}. Therefore, developing efficient circuit-synthesis approaches for preparing arbitrary quantum states has become a crucial problem for practical quantum applications. 

Recently, efficient approaches for QSP has been proposed exploring specific state structures such as sparsity \cite{mozafari2021efficient, gleinig2021efficient} and symmetry \cite{yqj3-hyxv, gard2020efficient,bond2025global}. Qubit reduction~(n-flow\cite{mozafari2021efficient}) is a divide-and-conquer algorithm that first prepares a partial amplitude distribution and then recursively reduces the remaining subproblem to fewer qubits \cite{araujo2021divide,mozafari2019preparation}.
The cardinality-reduction algorithm (m-flow) is an approach for preparing sparse quantum states~\cite{gleinig2021efficient}. At each recursive step, the number of non-zero amplitudes $m$ is reduced by merging certain amplitudes, thereby reducing the problem size from $m$ to $m'$ until only a single amplitude remains. Gonzales et al. proposed a quantum-walk-based approach for sparse quantum state preparation, which constructs a tree over the nonzero computational basis states and employs single-edge and self-loop quantum walks for amplitude transfer and phase adjustment~\cite{gonzales2025efficient}. By combining control reduction with walk-order optimization, their method achieves an $O(nm)$ CNOT-gate complexity without ancillary qubits.

A quantum state preparation circuit is typically composed of single-qubit gates and multi-qubit entangling gates, which usually have distinct error rate and characteristics. While single-qubit operations can be implemented with high fidelity on most quantum platforms, entangling gates/operations represent the major error source in experiments. Among various entangling operations, the controlled-NOT (CNOT) gate is widely chosen as a fundamental building block for quantum circuit synthesis and form a universal gate set with single qubit gates \cite{nielsen2010quantum}.  Consequently, number of CNOT gate is regarded as one of the major cost metrics for evaluating the efficiency and complexity of quantum circuits~\cite{shende2005synthesis,barenco1995elementary}. Therefore, minimizing the number of CNOT gates, or in general, two-qubit gates has become a central objective in practical quantum state preparation, motivating the development of resource-efficient synthesis methods with reduced entangling-gate requirements . To reduce the CNOT complexity of quantum state preparation, numerous synthesis approaches have been developed in recent years\cite{araujo2021divide,mozafari2019preparation,gleinig2021efficient,gonzales2025efficient}. Despite the diversity of these methods, most existing approaches follow an amplitude-oriented synthesis paradigm, where the target quantum state is constructed by exploiting the structure of its probability amplitudes~\cite{plesch2011quantum}. Early decomposition-based methods generate quantum circuits directly from the amplitude coefficients of the target state, providing general procedures for preparing arbitrary quantum states but often requiring a large number of entangling operations \cite{mottonen2004transformation,shende2005synthesis}.  More recently, automated synthesis methods have been developed to optimize quantum circuits systematically, including approaches based on exact or approximate optimization techniques that search for circuits with reduced CNOT gates \cite{wang2024quantum,wang2022quantumnas}.

While these approaches have achieved significant progress in reducing the resource cost of preparing certain quantum states, they  share the strategy of constructing quantum circuits by manipulating basis amplitudes. However, amplitude representation alone may not fully capture the intrinsic structure of a quantum state, particularly the underlying entanglement characteristics that determine the complexity of quantum state generation. 
This observation raises a fundamental question: \textit{should quantum states with different amplitude representations but equivalent entanglement properties require completely different preparation strategies}? Unlike classical data, where numerical representations often directly determine computational procedures, quantum states possess intrinsic structures beyond their amplitudes. In particular, entanglement plays a central role in determining the complexity of generating and manipulating quantum states, as it characterizes the non-classical correlations that cannot be reproduced by local operations alone \cite{horodecki2009quantum}. Therefore, a complete understanding of quantum state preparation requires not only considering the amplitude distribution of a target state but also taking into account its underlying entanglement structure. \textit{This motivates the development of an entanglement-aware representation for quantum states}, where states with equivalent entanglement characteristics can be treated within a unified preparation framework.

Quantum gates are fundamental building blocks of a quantum circuit, and can be categorized into single-qubit and multi-qubit operations. Single-qubit gates perform arbitrary rotations on individual qubits, and an arbitrary single-qubit unitary operation can be parameterized by three real parameters and is commonly represented as the $U_3$ gate:

\begin{equation}
U(\theta,\phi,\lambda)=
\begin{pmatrix}
\cos\frac{\theta}{2} & -e^{i\lambda}\sin\frac{\theta}{2}\\
e^{i\phi}\sin\frac{\theta}{2} & e^{i(\phi+\lambda)}\cos\frac{\theta}{2}
\end{pmatrix}.
\end{equation}
Multi-qubit gates, such as the CNOT gate, enable interactions between qubits and generate entanglement, which is essential for achieving quantum computational advantages. Furthermore, any multi-qubit unitary operation can be decomposed into a sequence of CNOT gates and arbitrary single-qubit gates\cite{nielsen2010quantum}.

In the noisy intermediate-scale quantum (NISQ) era, two-qubit gates, particularly CNOT gates, generally exhibit higher error rates than single-qubit gates on current quantum hardware. Therefore, reducing the number of CNOT gates in state preparation circuits can effectively decrease circuit complexity and improve the overall execution fidelity.  In this work, we consider the problem of minimizing the CNOT (or multi-qubit) gate count of a quantum circuit for preparing general quantum states.

\section{Results}\label{sec:results}
From the entanglement structure perspective, we propose a local-unitary-based quantum state preparation framework that reformulates the state synthesis problem in the space of LU orbits. The key idea is to separate local degrees of freedom from intrinsic entanglement structures and optimize the generation of entanglement rather than directly manipulating amplitude representations. Specifically, we first transform a target quantum state into its LU standard form, which provides a representative state containing the essential entanglement information while removing redundant local unitary freedoms~\cite{oeding2025tensor}. Then, we construct an LU orbit graph, where each node represents an LU equivalence class and entangling operations, particularly CNOT gates, serve as transitions between different orbits. Under this formulation, quantum state preparation can be converted into a shortest-path search problem, where the optimal path corresponds to a sequence of minimum entangling operations required to reach the target state. By exploiting this orbit-based representation, our framework (Sec. \ref{subsec_OBGS}) enables CNOT-efficient quantum state preparation while preserving the intrinsic entanglement characteristics of 
the state, as illustrated in Sec. \ref{subsec_exp}.

\subsection{LU Standard Form-Based Graph Search for Quantum State Preparation}\label{subsec_OBGS}

\paragraph{LU Standard Form and Canonicalization of quantum state}
A natural framework for characterizing states with equivalent entanglement structures is provided by local unitary (LU) equivalence. Two quantum states are considered LU equivalent if they can be transformed into each other through a tensor product of local unitary operations,
\[\ket{\psi'}=(U_1\otimes U_2\otimes \cdots U_n) \ket{\psi}\]
where $U_i$ represents a unitary operation acting on the $i$-th qubit \cite{dur2000three}. Unlike general quantum operations, LU transformations only modify the local basis of individual subsystems while preserving the entanglement properties of the state. Therefore, all states connected by LU transformations form an LU orbit, which contains states sharing the same intrinsic entanglement structure but potentially different amplitude representations. This observation suggests that quantum state preparation can be studied in the space of LU orbits rather than individual quantum states, providing an alternative perspective for reducing the complexity of entangling operations.

Given a target state of an $n$-qubit pure state
\begin{equation}
    \ket{\psi}
    = \sum_{i_1,\ldots,i_n\in\{0,1\}}
    T_{i_1 i_2 \cdots i_n}
    \ket{i_1 i_2 \cdots i_n},
    \label{eq:tensor_state}
\end{equation}
the amplitudes form an order-$n$ coefficient tensor $T\in(\mathbb{C}^{2})^{\otimes n}$. The standardization of the state can be contructed via the high-order
singular value decomposition (HOSVD) algorithm \cite{oeding2025tensor}, which calculate the HOSVD score using the Hermitian Gram matrix
\begin{equation}
    G_k = T_{(k)}T_{(k)}^{\dagger}.
    \label{eq:mode_gram}
\end{equation}
where $T_{(k)}$ denotes the mode-k unfolding of the amplitude tensor.

The purpose of the standardization step is to factor out local basis degrees of freedom before the entangling-gate search. But HOSVD alone does not always define a unique tensor representative. If an eigenvalue of $G_k$ is degenerate, any unitary rotation within the corresponding eigenspace gives an equally valid eigenbasis. In this case, we propose a method to further eliminate the residual block-unitary freedom, which is described in detail in Sec. \ref{sec:method}.

\paragraph{LU Orbit Graph Construction} After LU standardization, we construct a representative-state graph that captures transitions generated by entangling operations. For states whose residual freedom has been completely fixed, the node identifier is the canonicalized core tensor. For states with unresolved degenerate blocks, the node additionally retains $\mathcal{R}_{\mathrm{res}}$, and node equality is determined using Eq.~\eqref{eq:residual_equivalence}. This prevents numerical choices of eigenvectors inside a degenerate HOSVD block from creating duplicate nodes for the same LU class.

Let $\operatorname{Can}(\ket{\psi})$ denote the output of the standardization procedure above. A graph node is represented by
\begin{equation}
    v_i=\operatorname{Can}(\ket{\psi_i}),
\end{equation}
with the residual group stored when necessary. CNOT gates are used as elementary entangling transitions. For a directed control--target pair $(c,t)$, an edge is generated by
\begin{equation}
    \Omega_j
    =\operatorname{Can}\!\left(
    \operatorname{CNOT}_{c\rightarrow t}\Omega_i
    \right),
    \qquad
    v_i\xrightarrow{\operatorname{CNOT}_{c\rightarrow t}}v_j.
    \label{eq:canonical_graph_edge}
\end{equation}

At each BFS node, all $n(n-1)$ directed CNOT operations are applied to the current standardized representative. Each resulting tensor is standardized using \algref{alg:lu}. For a fully canonicalized state, the phase-fixed tensor provides the visited-set key. For a state with unresolved residual symmetry, an inexpensive invariant signature is first used for bucketing, followed by the residual-unitary equivalence test in Eq.~\eqref{eq:residual_equivalence} among candidates in the same bucket. The local transformations returned by each standardization step are stored together with the CNOT and predecessor information, because these local layers generally appear between CNOT gates when the reverse path is converted into a forward state-preparation circuit.
Currently we set a unit cost for each graph edge because it represents exactly one CNOT gate. In principle, the cost or weight of each edge can be set according to calibrated error rate and hardware topology. The resulting graph is denoted by
 $\mathcal{G}=(V,E)$.
A path in $\mathcal{G}$ therefore corresponds to a sequence of CNOT transitions between standardized representatives, and its path length equals the CNOT count of the corresponding representative-graph construction.

\paragraph{Shortest Path Problem Formulation and Graph Search with Frontier-cap}
After the state canonicalization and graph construction, the problem of state preparation is transformed to identifiing a transformation path from the initial state $\ket{0}^{\otimes n}$ to the LU orbit containing the target state $\ket{\psi}$. We formulate this as a shortest path problem in the LU orbit graph, where each node represents a distinct LU orbit, and edges correspond to transformations induced by CNOT gates. The goal is to find the minimal-cost path from the initial orbit of $\ket{0}^{\otimes n}$ to the orbit containing $\ket{\psi}$. Once the path is determined, local unitary operations can be applied to recover the target state within the final orbit.

We perform the search in the reverse direction, starting from the target state $\ket{\psi}$ and seeking the product state $\ket{0}^{\otimes n}$, since directly applying CNOT gates to the initial state $\ket{0}^{\otimes n}$ is ineffective (CNOT gates have no effect when all qubits are in the $\ket{0}$ state). The final state-preparation circuit is obtained by reversing the recovered transformation sequence. This avoids the trivial action of CNOT gates on $\ket{0}^{\otimes n}$ at the beginning of a forward-only search and allows every search depth to correspond directly to the number of CNOT transitions explored.

Because all graph edges have unit cost, breadth-first search returns a minimum-edge path within the constructed standardized-representative graph. The overall procedure is summarized in \algref{alg:bfs}.

\begin{algorithm}[H]
\caption{BFS-based LU Representative-Graph Traversal (LU-BFS)}
\label{alg:bfs}
\begin{algorithmic}[1]
\REQUIRE Target tensor $T_{\mathrm{tar}}$ of an $n$-qubit state; tolerances $\epsilon_{\lambda}$, $\epsilon_{\mathrm{amp}}$, and $\epsilon_{\mathrm{LU}}$
\ENSURE Minimum CNOT depth within the constructed representative graph and the reconstructed state-preparation path

\STATE $(\Omega_0,\mathbf{U}^{(0)},\mathcal{R}_0)\gets\mathrm{LUStandardize}(T_{\mathrm{tar}})$
\STATE Initialize queue $Q\gets[\Omega_0]$
\STATE Initialize visited-node structure $S\gets\{\mathrm{NodeSignature}(\Omega_0,\mathcal{R}_0)\}$
\STATE Initialize backtrace map $M$ and set $\mathrm{level}\gets0$

\WHILE{$Q$ is not empty}
    \FOR{each standardized tensor $\Omega$ in the current BFS layer}
        \IF{$1-|\langle0^n|\Omega\rangle|^2<\epsilon_{\mathrm{LU}}$}
            \STATE Reconstruct and invert the stored CNOT and local-unitary layers
            \RETURN $(\mathrm{level},\text{state-preparation path})$
        \ENDIF
        \FOR{each directed pair $(c,t)$ with $c\neq t$}
            \STATE $g\gets\operatorname{CNOT}_{c\rightarrow t}\Omega$
            \STATE $(\Omega',\mathbf{U}',\mathcal{R}')\gets\mathrm{LUStandardize}(g)$
            \IF{$\mathrm{SameLUNode}(\Omega',\mathcal{R}',S)=\mathrm{false}$}
                \STATE Append $\Omega'$ to $Q$ and register its node signature in $S$
                \STATE Store predecessor, $(c,t)$, and $\mathbf{U}'$ in $M$
            \ENDIF
        \ENDFOR
    \ENDFOR
    \STATE $\mathrm{level}\gets\mathrm{level}+1$
\ENDWHILE
\RETURN no path found within the specified search limits
\end{algorithmic}
\end{algorithm}

\begin{figure*}
    \centering
    \includegraphics[width=\columnwidth]{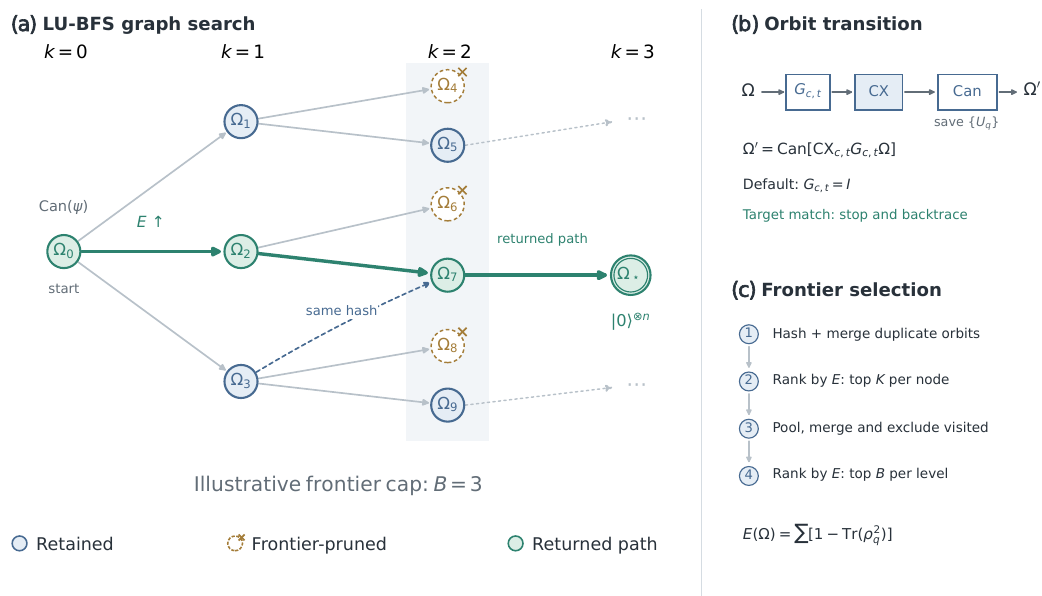}
    \caption{Illustration of the LU-BFS graph search algorithm with frontier cap.}
    \label{fig:graph_search}
\end{figure*}

To control search breadth, LU-BFS applies a frontier cap, retaining at most \(B\) representatives for expansion at the next CNOT-count level. Successors are LU-normalized and deduplicated using hashes of their normalized tensors. An optional per-node limit \(K\) first retains the lowest-entanglement candidates from each parent; the survivors are then pooled, merged across parents, filtered against visited states, and ranked to select the next frontier. The ranking score is the entanglement entropy, defined as \(E(\Omega)=\sum_q[1-\operatorname{Tr}(\rho_q^2)]\). We mention that this score is empirically choosen and is designed for start state of a pure state (for example $\ket{0}^{\otimes n}$).  When local-frame sampling is enabled, successors take the form \(\operatorname{Can}[\mathrm{CX}_{c,t}G_{c,t}\Omega]\), where \(G_{c,t}\) are a pre-defined set of products of local gates on the active CNOT pair. Thus, the frontier cap limits retained search width, while sampled frames broaden the available transitions. The complete search strategy is illustrated in \figref{fig:graph_search}.

\subsection{Numerical experiment}\label{subsec_exp}
We illustrate the effectiveness and efficiency of our method via numerical experiment. We primarily tested the Dicke states and random quantum states $RAND(n,m)$, where $n$ denotes the number of qubits and $m$ denotes the number of non-zero bases. Numerical experiments are conducted on a server with
an Intel Xeon E5-2650 CPU and 512GB RAM. All code for LU method are implemented in python. The implementation of  AP and CTQW algorithm is taken from the release code of the paper \cite{wang2024quantum} and   \cite{gonzales2025efficient}.  For every synthesized circuit, we verify its correctness employing Qiskit simulators and evaluate the number of CNOT gates\cite{contributors2023qiskit}.


\paragraph{Illustrating Example}
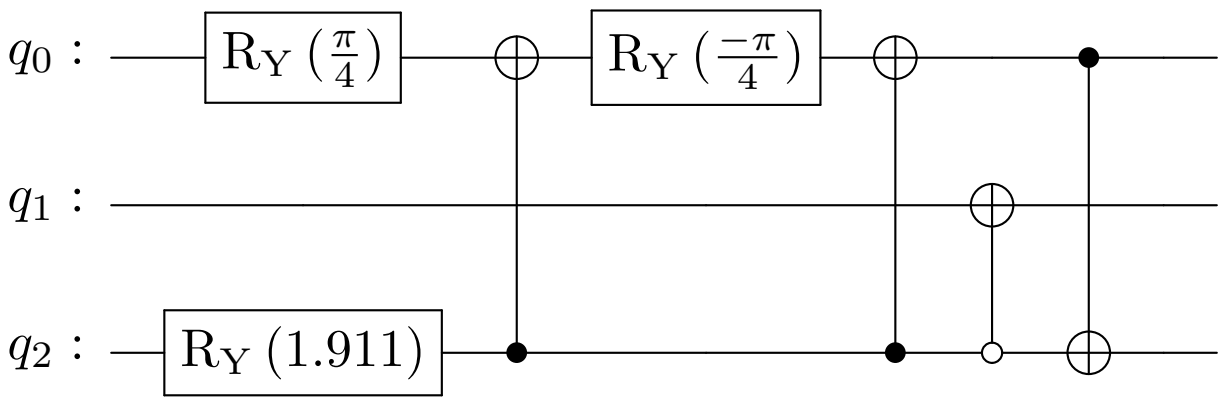
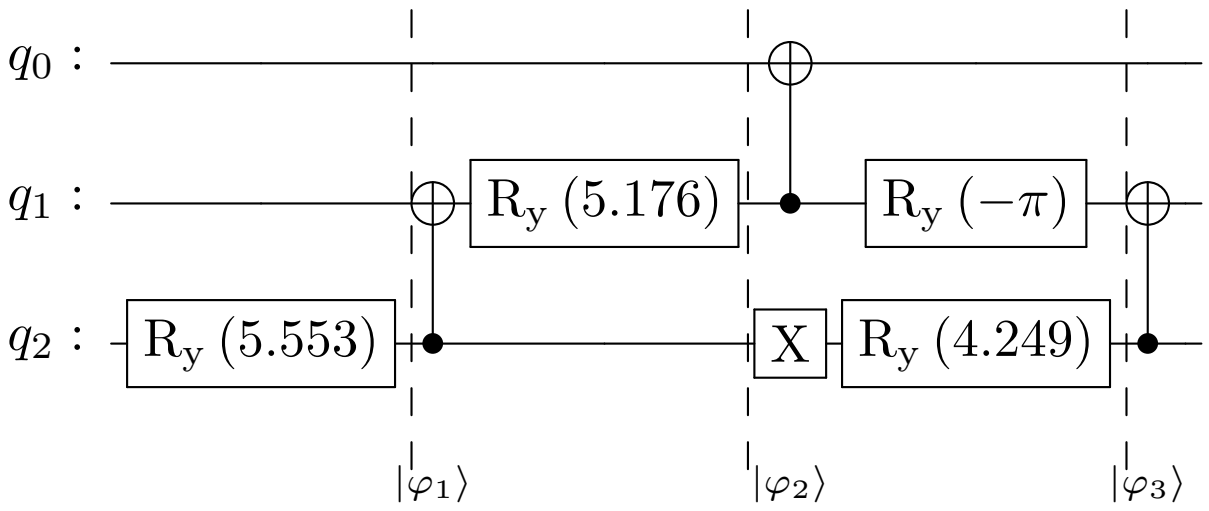
\begin{figure*}
\centering
\subfigure[Quantum circuit by AP algorithm]{
\centering
\label{fig:ap}
\begin{minipage}[t]{0.5\linewidth}
\centering
\scalebox{1.0}{
\Qcircuit @C=1.0em @R=1.0em @!R { \\
                \nghost{{q}_{0} :  } & \lstick{{q}_{0} :  } & \gate{\mathrm{R_Y}\,(\mathrm{\frac{\pi}{4}})} & \targ & \gate{\mathrm{R_Y}\,(\mathrm{\frac{-\pi}{4}})} & \targ & \qw & \ctrl{2} & \qw & \qw\\
                \nghost{{q}_{1} :  } & \lstick{{q}_{1} :  } & \qw & \qw & \qw & \qw & \targ & \qw & \qw & \qw\\
                \nghost{{q}_{2} :  } & \lstick{{q}_{2} :  } & \gate{\mathrm{R_Y}\,(\mathrm{1.911})} & \ctrl{-2} & \qw & \ctrl{-2} & \ctrlo{-1} & \targ & \qw & \qw\\
\\ }}
\vspace{8pt}
\end{minipage}
}
\hspace{2cm} 
\subfigure[Quantum circuit by our algorithm.]{
\centering
\label{fig:ours}
\begin{minipage}[t]{0.5\linewidth}
\centering
\scalebox{1.0}{
\Qcircuit @C=0.3em @R=1.0em @!R { \\
\nghost{{q}_{0} :  } & \lstick{{q}_{0} :  } & \qw & \ar@{--}[]+<-.4em,1em>;[d]+<-.4em,-5em> \qw &\ar@{--}[]+<2.7em,1em>;[d]+<2.7em,-5em>\qw & \targ &  \qw & \ar@{--}[]+<-.4em,1em>;[d]+<-.4em,-5em>\qw & \qw & \qw\\
\nghost{{q}_{1} :  } & \lstick{{q}_{1} :  } & \qw & \targ & \gate{\mathrm{R_y}\,(\mathrm{5.176})} & \ctrl{-1} & \gate{\mathrm{R_y}\,(\mathrm{-\pi})} & \targ & \qw & \qw\\
\nghost{{q}_{2} :  } & \lstick{{q}_{2} :  } & \gate{\mathrm{R_y}\,(\mathrm{5.553})} & \ctrl{-1} & \qw & \gate{\mathrm{X}} & \gate{\mathrm{R_y}\,(\mathrm{4.249})} & \ctrl{-1} & \qw & \qw\\
&&&\mbox{\footnotesize $\ket{\varphi_1}$} && \mbox{\footnotesize $\ket{\varphi_2}$} && \mbox{\footnotesize $\ket{\varphi_3}$}
    \\ }
}
\vspace{8pt}
\end{minipage}
}
\caption{Synthesized quantum circuits by AP and LU-BFS algorithms for preparing $\ket{D_1^3}$ state.}
\label{fig:motivation}
\end{figure*}


To illustrate our approach, we show  the preparation circuits of the Dicke state $\ket{D_1^3} = \frac{1}{\sqrt{3}} (\ket{001} + \ket{010} + \ket{100})$  constructed by the AP algorithm\cite{wang2024quantum} as well as our method using the LU standard form as an intermediate result.

\figref{fig:ap} shows the circuit for AP algorithm preparation of the state $\ket{\psi}$. In this circuit, CNOT gates are primarily responsible for transforming the basis states, but they do not merge multiple basis states into one.

AP algorithm merges the amplitudes of different bases, the circuit construction depends heavily on carefully selecting $R_y$ and CRY gates. To overcome this constraint, we design a new circuit architecture shown in \figref{fig:ours}. Unlike the AP~algorithm, which enforces a monotonically decreasing number of non-zero basis states, our approach uses LU standard form to extract the entanglement information of quantum states as an intermediate result to guide the synthesis of circuits. 
For instance, the intermediate state 
\begin{equation}
    \ket{\varphi_2} = 0.795\ket{000}-0.188\ket{001}-0.491\ket{010}-0.304\ket{011},
\end{equation}
as a result of LU standard form, contains more non-zero basis than the target state $\ket{\psi}$. The LU standardized representation provides a more favorable route through the entanglement structure of the state space, enabling the final circuit to be synthesized using only three CNOT gates. 

\paragraph{Preparation of Dicke States}
Dicke states are highly entangled, versatile quantum states that find applications in quantum information, quantum metrology, and combinatorial optimization algorithms. They are particularly valuable as initial states representing feasible solutions in the Quantum Approximate Optimization Algorithm (QAOA) \cite{bartschi2019deterministic}. A Dicke state belongs to a class of symmetric many-body quantum states that describe a superposition of $n$ qubits with a fixed number of $k$ excitations. Mathematically, the $k$-excitation Dicke state of an $n$-qubit system is denoted as:
\begin{equation}
    \ket{D^n_k} = \frac{1}{\sqrt{\binom{n}{k}}} \sum_{\text{all } k\text{-excited permutations}} \ket{\underbrace{1 \ldots 1}_{k}\underbrace{0 \ldots 0}_{n-k}},
    \label{eq:excited_permutations}
\end{equation}
which, among all $n$ qubits, has exactly $k$ qubits in the $\ket{1}$ state and the rest in the $\ket{0}$ state.

\begin{table}[htbp]
\centering
\caption{CNOT number comparison of synthesized circuits for Dicke states preparation. }
\label{tab:dicke}
\begin{tabular}{cccccccccc}
\hline
\multicolumn{8}{c}{Dicke State (n,k)}                                           \\ \hline
n & \multicolumn{1}{c|}{k}          & manual\cite{mukherjee2020preparing} & m-flow\cite{gleinig2021efficient} & n-flow\cite{mozafari2021efficient} & AP\cite{wang2024quantum}     &    \multicolumn{1}{c|}{CTQW\cite{gonzales2025efficient}}     & LU-BFS  & AP+LU  & CTQW+LU        \\ \hline
3 & \multicolumn{1}{c|}{1} & 4      & 5      & 6      & 4    &   \multicolumn{1}{c|}{5}  &  3   & \textbf{3}  & \textbf{3}  \\
4 & \multicolumn{1}{c|}{1} & 7      & 9      & 14     & 7     &  \multicolumn{1}{c|}{8}  & \textbf{5} & 6  & \textbf{5}  \\
4 & \multicolumn{1}{c|}{2} & 12     & 24     & 14     & 6     &  \multicolumn{1}{c|}{8}  & \textbf{5} & \textbf{5}  & \textbf{5}  \\
5 & \multicolumn{1}{c|}{1} & 10     & 13     & 30     & 10    &  \multicolumn{1}{c|}{11}  &  11    & \textbf{9}    & \textbf{9}  \\
5 & \multicolumn{1}{c|}{2} & 20     & 67     & 30     & 16    &  \multicolumn{1}{c|}{20}  & -     & \textbf{15}    & 19   \\
6 & \multicolumn{1}{c|}{1} & 13     & 17     & 62     & 13    &  \multicolumn{1}{c|}{14}   & -     & \textbf{12}    & \textbf{12}  \\
6 & \multicolumn{1}{c|}{2} & 28     & 117    & 62     & 34    &  \multicolumn{1}{c|}{25}  & -     & 32    & \textbf{24}       \\
6 & \multicolumn{1}{c|}{3} & 33     & 231    & 62     & 25    &  \multicolumn{1}{c|}{25}  & -     &   \textbf{23}  & 24       \\ \hline
\end{tabular}
\end{table}

In this experiment, we compare our method to manual design and four QSP algorithms: a cardinality reduction method~($m$-flow) \cite{gleinig2021efficient}, a qubit reduction method~($n$-flow) \cite{mozafari2021efficient}, exact-CNOT algorithm~(AP) \cite{wang2024quantum} and the continuous-time quantum walk method (CTQW)\cite{gonzales2025efficient} . Table \ref{tab:dicke} shows the CNOT cost of different algorithms for the preparation of Dicke states with number of qubit $n$ from 3 to 6. The LU-BFS column denotes the result of directly applying our LU graph search. For relatively large-scale states which necessitate circuit with large number of CNOT gates, directly running LU-BFS may fail to produce result in reasonable time or because no valid path is found. Thus we employ another strategy which we select the synthesized circuits by the other algorithms as the reference for the LU run. Specifically, we divide the  circuits into subcircuits each consisting of four CNOT gates. Then the LU-BFS algorithm is  applied to the start and end states of the subcircuits. The final circuit are produced by combining each optimized subcircued it segment. The corresponding result is listed in the "*+LU" column in the result table. It can be seen that our algorithm has achieved further improvement over the AP-based exact-CNOT synthesis algorithm and the CTQW algorithm. 
 
Additionally, as shown in  Appendix \ref{appendix}, the LU-BFS methods achieve the theoretically minimal number of CNOT gates for preparing Dicke state $\ket{D_1^3}$ and $\ket{D_1^4}$. Overrall, by incorporating LU standard form based representation space, our method can further improve already competitive baseline methods, showing the effectiveness of our approach. 

\paragraph{Preparation of random sparse states}
In this section,  experiment is conducted primarily on small-scale random states. A random state is a sparse pure quantum state with random complex amplitudes. For an \(n\)-qubit state with sparsity \(m\), we select \(m\) distinct computational-basis states uniformly without replacement. Each selected state receives an independent unnormalized coefficient \(r_j\sim U[0,1)\) and \(\phi_j\sim U[0,2\pi)\). The coefficients are then normalized to obtain
\[
|\psi\rangle=\left( 1/ \sqrt{\sum_{j=1}^{m}r_j^2} \right)
\displaystyle\sum_{j=1}^{m}r_j e^{i\phi_j}|b_j\rangle,
\]
where the \(|b_j\rangle\) are the selected basis states; all other amplitudes are zero. Random generation uses a fixed seed for reproducibility. This procedure samples random sparse states, not Haar-random states. Within this domain, algorithmic improvements allow for clearer comparative results and avoid complications arising from the high complexity and resource demands of constructing initial circuits for large-scale quantum states. In other words, the experiments emphasize algorithmic performance at a controllable scale.

We test our method with states of different qubit numbers and cardinalities. Our benchmark consists of random states with qubit number $ n \in \{3, 4, 5\} $ and number of non-zero basis $n \le m \le 8$. We generate 100 random quantum states for each case and summarize the total number of CNOT gates in the synthesized circuits by the AP and CTQW  algorithms. For all the result, we use circuits of AP and CTQW algorithm as template and report the result of LU-BFS on these synthesized circuit, as in the DICKE state benchmark.

\begin{table}[htbp]
\centering
\caption{Comparison of Exact-CNOT,CTQW and LU-BFS for preparing random quantum states with real amplitudes. Values under each algorithm are averaged CNOT number over 100 states. }
\label{tab:rand}
\begin{tabular}{cc|ccc|ccc}
 \hline
\multicolumn{8}{c}{Random State with Real Amplitude}            \\
\hline
n    & m    & AP   & AP + LU   &  Improv. \%  &  CTQW      & CTQW + LU    &  Improv. \%  \\ \hline
3    & 3    & 2.89  & 1.65    &  42.9\%  &  2.88      & 1.65  &  42.7\% \\
3    & 4    & 4.82  & 3.37    &  30.1\%  &  4.50      & 3.37  &  25.1\% \\
4    & 4    & 5.81  & 4.69    &  19.3\%  &  6.18      & 4.99  &  19.3\%\\
4    & 5    & 7.62  & 6.63    &  13.0\%  &  8.87      &  7.60  & 14.3\% \\
4    & 6    & 9.49   & 8.49   &  10.5\%  &  11.09     &  9.97  & 10.1\% \\
4    & 7    & 11.92  & 10.92   &  8.39\% &  13.51     & 12.29  & 9.03\% \\
4    & 8    & 15.44  & 14.44   &  6.48\% &  16.34     &  15.21  & 6.92\% \\
5    & 5    & 8.89   & 7.65    &  13.9\%  &  10.39     &  9.14  & 12.03\% \\
5    & 6    & 10.90*   & 9.91*    &  9.08\% &  13.66       &  12.37   & 9.44\% \\
5    & 7    & 12.80*  & 11.78*   &  7.97\% &  17.09     & 16.01   & 6.32\% \\
5    & 8    & 15.22*  & 14.22*  &  6.6\% &  20.30     & 19.21   & 5.32\% \\ 
\hline
\end{tabular}
*For 100 test states with (n,m)=(5,6),(5,7),(5,8), the AP-based Exact-CNOT algorithm only generates valid result for some of the states (97,41,9 out of 100 respectively) in pre-specified time limit. Thus we apply AP+LU only on those states and report the corresponding result.
\end{table}

\begin{figure*}
\subfigure[LU+AP compared to the AP algorithm]{
\includegraphics[width=0.45\textwidth]{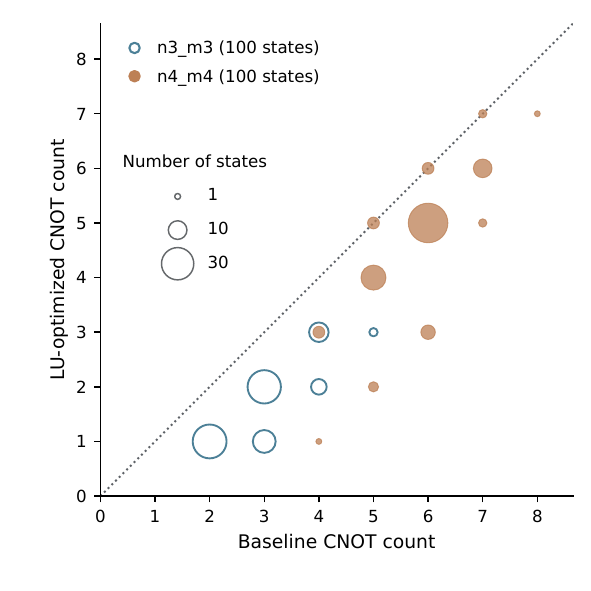}
}
\hspace{1cm} 
\subfigure[LU+CTQW compared to the CTQW algorithm]{
\includegraphics[width=0.45\textwidth]{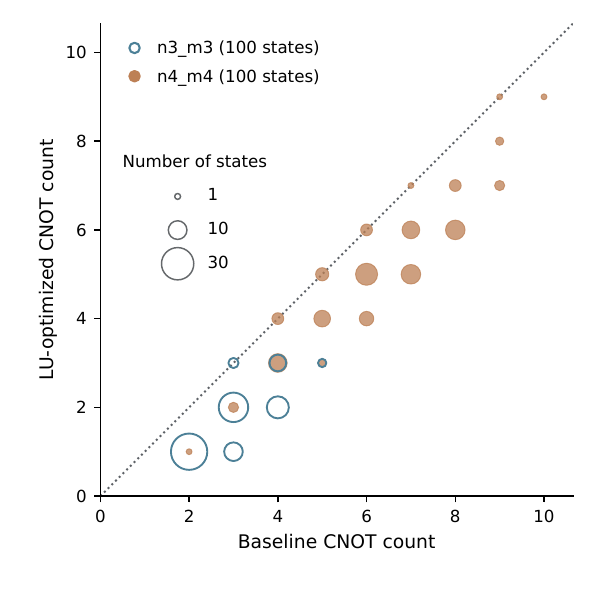}
}
\caption{The CNOT count statistics of LU optimized circuits compared to the (a) Exact-CNOT and (b) CTQW synthesized circuits for real amplitude random states with (n,m) = (3,3) and (4,4).}
\label{fig:bycasereduction}
\end{figure*}

We test seperately for quantum states with real amplitudes and complex amplitudes.  Table \ref{tab:rand} shows the result for real amplitude states ($\phi=0$). Our algorithm achieves an average reduction of 12.38\% and 10.42\% in the number of CNOT gates for the tested random states (100 for each $n,m$ case) on the circuits with AP and CTQW algorithm seperately. In small scale states like (n,m)=(3,3), LU method achieve an impressive reduction of 42.9\% and 42.7\% on the AP and CTQW circuits respectively. \figref{fig:bycasereduction} shows the reduction distribution across the states with (n,m)=(3,3) and (4,4).  We can see that applying LU algorithm achieves CNOT reduction in majority of the 200 cases, with largest reduction of three CNOT gates in the AP result and two in the CTQW case. Meanwhile the decreases is evenly distributed across one and two for the CTQW result.

We also tested random state with complex amplitude. We do not include the AP algorithm because it can only deal with state with real amplitudes. The result is listed in Table \ref{tab:rand2}, which shows similar CNOT reduction as the real amplitude case. The complex-amplitude benchmark demonstrates LU’s effectiveness as a circuit post-optimizer beyond real-valued target states. Across 1,100 random sparse states with random magnitudes and phases, applying LU optimization to CTQW synthesized circuits reduced the total CNOT count from 12,693 to 11,368, a 10.44\% reduction.  These results support LU’s practical value as an optimization method for both real and complex-amplitude state-preparation circuits,

\begin{table}[htbp]
\centering
\caption{Comparison of CTQW and LU-BFS  for preparing random quantum states with complex amplitudes. Values under each algorithm are averaged CNOT number over 100 states.}
\label{tab:rand2}
\begin{tabular}{cc|ccc}
 \hline
\multicolumn{5}{c}{Random State with Complex Amplitude}            \\
\hline
n    & m     &  CTQW      & CTQW + LU    &  Improv. \%  \\ \hline
3    & 3     &  2.97	  &  1.68	  &  43.4\% \\
3    & 4     &  4.64	  &  3.57  &  23.1\% \\
4    & 4     &  6.48      &  5.23  &  19.3\%\\
4    & 5     &  8.87      &  7.67  & 13.5\% \\
4    & 6     &  10.85     &  9.60  & 12.5\% \\
4    & 7     &  14.04     & 12.88  & 8.26\% \\
4    & 8     &  16.85     & 15.70  & 6.82\% \\
5    & 5     &  10.72     &  9.38  & 12.5\% \\
5    & 6     &  14.00	  &  12.67   & 9.50\% \\
5    & 7     &  16.86     & 15.77   & 6.47\% \\
5    & 8     &  20.65	  & 19.53   & 5.42\% \\ 
\hline
\end{tabular}
\end{table}

We observe that for the same qubit number $n$, the optimization percentage decreases as cardinality $m$ or circuit complexity increases. Further investigation found that the optimization is mostly achieved in the first subcircuit leading to the initial state $\ket{0}^{\otimes n}$.  This implies further investigation and possible improvement to the current algorithm, for example the optimal choise of circuit window for optimization.

In summary, we show that our method reduces the CNOT number in synthesized circuits for both Dicke states and general (sparse) states preparation compared to state-of-the-art methods. Moreover, our algorithm achieves the theoretically minimal number of CNOT gates for certain quantum states such as Dicke state $\ket{D_1^3}$ and $\ket{D_1^4}$. This improvement stems from utilizing the LU standard form to extract the implicitly entanglement information of quantum states and mitigate the influence of local unitary freedom. 

\section{Method}\label{sec:method}




\subsection{Local unitary equivalence and LU orbit}
In quantum information theory, quantum states are often characterized not only by their state vectors but also by the equivalence relations that preserve their intrinsic physical properties. Among these equivalence relations, local unitary (LU) equivalence plays a fundamental role in describing quantum states with identical entanglement characteristics. Two n-qubit pure states $\ket{\psi}$ and $\ket{\phi}$ are said to be LU equivalent if there exist local unitary operators $U_1,U_2,\dots,U_n$, such that
\begin{equation}
    \ket{\phi} = \left(U_1 \otimes U_2 \otimes \cdots \otimes U_n\right)\ket{\psi}.
\end{equation}

Here, each $U_i$ acts only on the corresponding subsystem and performs a local basis transformation without introducing interactions between different qubits. Since local unitary operations cannot change the entanglement properties of a quantum state, LU equivalent states share the same entanglement structure while potentially possessing different amplitude representations \cite{dur2000three}.

The set of all quantum states that can be reached from a given state through local unitary transformations constitutes an LU equivalence class, which is commonly known as the local unitary orbit (LU orbit). It is defined as
\begin{equation}\label{eq:oribit}
    \mathcal{O}_{LU}\bigl(\ket{\psi}\bigr) = \Bigl\{ \bigl(U_1 \otimes U_2 \otimes \cdots \otimes U_n\bigr)\ket{\psi} \,\big|\, U_i \in \mathrm{U}(2) ,i=1,...,n\Bigr\}.
\end{equation}

The LU orbit provides a natural representation of quantum states by grouping together states with identical entanglement properties under local transformations. Instead of considering each state vector as an independent object in the exponentially large Hilbert space, LU orbit representation allows states to be analyzed according to their underlying entanglement structures. This orbit-based description provides a different perspective for studying quantum state transformations and forms the theoretical foundation for entanglement-aware quantum state preparation.

\subsection{LU Standard Form Representation}
A complete complex amplitude vector uniquely specifies a pure quantum state, but different amplitude vectors related by local unitaries may share the same LU-invariant entanglement properties. To reduce the redundancy associated with local basis choices, we follow the high-order
singular value decomposition (HOSVD) method by Oeding and Tan~\cite{oeding2025tensor}. First we transform an $n$-qubit target state into an HOSVD-based LU-standardized representation. 

Given an $n$-qubit pure state
\begin{equation}
    \ket{\psi}
    = \sum_{i_1,\ldots,i_n\in\{0,1\}}
    T_{i_1 i_2 \cdots i_n}
    \ket{i_1 i_2 \cdots i_n},
    \label{eq:tensor_state}
\end{equation}
the amplitudes form an order-$n$ coefficient tensor $T\in(\mathbb{C}^{2})^{\otimes n}$. For mode $k$, let $T_{(k)}$ denote the mode-$k$ unfolding and define the Hermitian Gram matrix
\begin{equation}
    G_k = T_{(k)}T_{(k)}^{\dagger}.
    \label{eq:mode_gram}
\end{equation}
The ordered eigendecomposition of $G_k$ is written as
\begin{equation}
    G_k = U_k\Lambda_k U_k^{\dagger},
    \qquad
    \Lambda_k
    = \bigoplus_{a=1}^{r_k}\lambda_{k,a} I_{m_{k,a}},
    \label{eq:block_spectrum}
\end{equation}
where $\lambda_{k,1}>\lambda_{k,2}>\cdots>\lambda_{k,r_k}$ are the distinct eigenvalues and $m_{k,a}$ is the multiplicity of the $a$-th eigenvalue block. The corresponding HOSVD core is
\begin{equation}
    \Omega
    = T\times_1 U_1^{\dagger}
      \times_2 U_2^{\dagger}
      \cdots
      \times_n U_n^{\dagger},
    \label{eq:hosvd_core}
\end{equation}
so that
\begin{equation}
    T
    = \Omega\times_1 U_1
      \times_2 U_2
      \cdots
      \times_n U_n.
    \label{eq:hosvd_reconstruction}
\end{equation}
Here $\times_k$ denotes the mode-$k$ tensor--matrix product. Because all $U_k$ are local unitaries, $\Omega$ is LU-equivalent to the original state and retains all LU-invariant properties.

HOSVD alone does not always define a unique tensor representative.  If an eigenvalue of $G_k$ is degenerate, any unitary rotation within the corresponding eigenspace gives an equally valid eigenbasis.  For the degenerate case, further canonicalization needed after we get the HOSVD core \ref{eq:hosvd_core} from the HOSVD procedure. Below we describe the procedure.

\paragraph{Residual block-unitary freedom.}
Specifically, for
\begin{equation}
    W_k
    = \bigoplus_{a=1}^{r_k}W_{k,a},
    \qquad
    W_{k,a}\in U(m_{k,a}),
    \label{eq:residual_block_unitary}
\end{equation}
the matrix $U_kW_k$ diagonalizes the same $G_k$, while the core changes as
\begin{equation}
    \Omega
    \longrightarrow
    \Omega\times_1W_1^{\dagger}\cdots\times_nW_n^{\dagger}.
    \label{eq:residual_action}
\end{equation}
Thus, repeated local spectra leave a residual block-unitary group
\begin{equation}
    \mathcal{R}
    = \mathcal{R}_1\times\cdots\times\mathcal{R}_n,
    \qquad
    \mathcal{R}_k\simeq\prod_{a=1}^{r_k}U(m_{k,a}).
    \label{eq:residual_group}
\end{equation}
Simply orthogonalizing the eigenvectors inside a degenerate block does not remove this freedom, because the eigensolver already returns an orthonormal basis and any orthonormal basis of the degenerate subspace is equally valid.

\paragraph{Degenerate-block refinement.}
We therefore introduce a second canonicalization stage that progressively refines degenerate eigenspaces using higher-order, tensor-derived Hermitian covariants. For a subsystem set $S$ containing qubit $k$, define
\begin{equation}
    \rho_S = \operatorname{Tr}_{\bar S}
    \left(\ket{\Omega}\!\bra{\Omega}\right),
\end{equation}
and construct the local covariant family
\begin{equation}
    A_k^{(S,p)}
    = \operatorname{Tr}_{S\setminus\{k\}}
    \left[\left(\rho_S\right)^p\right],
    \qquad p=2,3,\ldots .
    \label{eq:local_covariant}
\end{equation}
Under a residual local transformation, $A_k^{(S,p)}$ transforms by conjugation on subsystem $k$. Hence, if $P_{k,a}$ is the projector onto an unresolved degenerate block, the restricted operator
\begin{equation}
    A_{k,a}^{(S,p)}
    = P_{k,a} A_k^{(S,p)} P_{k,a}
    \label{eq:restricted_covariant}
\end{equation}
can be diagonalized inside that block without introducing an external basis convention. Whenever its spectrum is nondegenerate, the ordered eigenvectors define a preferred basis and split the original block into smaller blocks. The transformation is applied to the core and accumulated into the local factor,
\begin{equation}
    \Omega\leftarrow \Omega\times_k W_k^{\dagger},
    \qquad
    U_k\leftarrow U_k W_k.
    \label{eq:update_core_unitary}
\end{equation}
An ordered hierarchy of subsystem sets $S$ and powers $p$ is used recursively until no remaining block can be further refined. This produces a decreasing stabilizer chain of residual groups. If only one-dimensional blocks remain, the residual freedom consists solely of local phases. If a higher-dimensional block remains after the refinement hierarchy, it is retained explicitly as a residual symmetry and is handled by an LU-equivalence test during graph-node identification rather than being assigned an arbitrary eigenbasis.

\paragraph{Phase canonicalization.}
When the residual blocks are one-dimensional, the remaining ambiguity can be written, up to an irrelevant global phase, as
\begin{equation}
    D_k(\theta_k)=\operatorname{diag}(1,e^{i\theta_k}).
\end{equation}
Let $\mathcal{S}=\{\mathbf v:\,|\Omega_{\mathbf v}|>\epsilon_{\mathrm{amp}}\}$ be the support of the core and let $\mathbf p$ be the lexicographically first element of $\mathcal{S}$. From the remaining support vectors, we deterministically select a maximal linearly independent set of differences
\begin{equation}
    \mathbf d^{(j)}=\mathbf v^{(j)}-\mathbf p.
\end{equation}
The local phase vector $\boldsymbol\theta=(\theta_1,\ldots,\theta_n)^{\mathsf T}$ is chosen as the minimum-norm solution of
\begin{equation}
    \boldsymbol\theta^{\mathsf T}\mathbf d^{(j)}
    = \arg\Omega_{\mathbf v^{(j)}}-\arg\Omega_{\mathbf p}
    \quad (\mathrm{mod}\ 2\pi),
    \label{eq:phase_fixing}
\end{equation}
and the global phase is set to
\begin{equation}
    \gamma=\arg\Omega_{\mathbf p}
    -\boldsymbol\theta^{\mathsf T}\mathbf p.
\end{equation}
The phase-fixed core is then
\begin{equation}
    \Omega'_{\mathbf v}
    =e^{-i(\gamma+\boldsymbol\theta^{\mathsf T}\mathbf v)}\Omega_{\mathbf v}.
    \label{eq:phase_fixed_core}
\end{equation}
The same phase operations are accumulated into the local matrices $U_k$, so that the reconstruction relation in Eq.~\eqref{eq:hosvd_reconstruction} is preserved exactly (up to the physically irrelevant global phase). This phase convention makes the selected anchor and independent support coefficients real and nonnegative.

For generic states whose local spectra can
be completely refined to one-dimensional blocks, the above procedure gives a deterministic LU-standardized representative. For nongeneric states with unresolved residual symmetry, we retain the residual group $\mathcal{R}_{\mathrm{res}}$. Two such cores $\Omega$ and $\Phi$ are treated as the same LU node when
\begin{equation}
    d_{\mathcal R}(\Omega,\Phi)
    =\min_{\substack{W_k\in\mathcal R_{\mathrm{res},k}\\ \gamma\in[0,2\pi)}}
    \left\|
    \ket{\Phi}
    -e^{i\gamma}
    \left(\bigotimes_{k=1}^{n}W_k\right)
    \ket{\Omega}
    \right\|_2
    <\epsilon_{\mathrm{LU}}.
    \label{eq:residual_equivalence}
\end{equation}
This avoids falsely splitting one LU orbit into multiple graph nodes because of arbitrary eigenvectors returned inside degenerate HOSVD blocks. The overall standardization procedure is summarized in \algref{alg:lu}. The construction follows the HOSVD-based LU framework in \cite{oeding2025tensor} and explicitly retains the residual local freedom that remains in degenerate cases.

\begin{algorithm}[H]
\caption{Local Unitary Standardization of a Tensor}
\label{alg:lu}
\begin{algorithmic}[1]
\REQUIRE Tensor $T\in(\mathbb{C}^{2})^{\otimes n}$; spectral tolerance $\epsilon_{\lambda}$; amplitude tolerance $\epsilon_{\mathrm{amp}}$; LU tolerance $\epsilon_{\mathrm{LU}}$
\ENSURE Standardized core $\Omega$; accumulated local unitaries $\mathbf{Us}=\{U_k\}_{k=1}^{n}$; residual block groups $\mathcal{R}_{\mathrm{res}}$

\STATE Initialize $\mathbf{Us}\gets[\,]$ and block list $\mathbf{B}\gets[\,]$
\FOR{$k\gets1$ to $n$}
    \STATE $M_k\gets\mathrm{mode\_unfold}(T,k)$
    \STATE $G_k\gets M_kM_k^{\dagger}$; $G_k\gets(G_k+G_k^{\dagger})/2$
    \STATE $\{\lambda_{k,j},v_{k,j}\}\gets\mathrm{eigh}(G_k)$
    \STATE Sort $\{\lambda_{k,j},v_{k,j}\}$ by decreasing $\lambda_{k,j}$
    \STATE $B_k\gets\mathrm{DegenerateBlocks}(\{\lambda_{k,j}\},\epsilon_{\lambda})$
    \STATE $U_k\gets[v_{k,1}\;v_{k,2}]$
    \STATE Append $U_k$ to $\mathbf{Us}$ and $B_k$ to $\mathbf{B}$
\ENDFOR

\STATE $\Omega\gets T$
\FOR{$k\gets1$ to $n$}
    \STATE $\Omega\gets\Omega\times_k U_k^{\dagger}$
\ENDFOR

\STATE Construct a deterministic ordered family $\mathcal{A}$ of covariants $A_k^{(S,p)}$ from Eq.~\eqref{eq:local_covariant}
\REPEAT
    \STATE $\mathrm{changed}\gets\mathrm{false}$
    \FOR{$k\gets1$ to $n$}
        \FOR{each unresolved block $b\in B_k$ with $\dim(b)>1$}
            \FOR{each covariant $A\in\mathcal{A}$ associated with mode $k$}
                \STATE $A_b\gets P_b A P_b$
                \IF{$A_b$ splits block $b$ by more than $\epsilon_{\lambda}$}
                    \STATE $W_b\gets$ ordered eigenvectors of $A_b$
                    \STATE Embed $W_b$ into a block-diagonal $W_k$ acting as identity outside $b$
                    \STATE $\Omega\gets\Omega\times_k W_k^{\dagger}$
                    \STATE $U_k\gets U_kW_k$
                    \STATE Split $b$ according to the ordered eigenspaces of $A_b$
                    \STATE $\mathrm{changed}\gets\mathrm{true}$; \textbf{break}
                \ENDIF
            \ENDFOR
        \ENDFOR
    \ENDFOR
\UNTIL{$\mathrm{changed}=\mathrm{false}$}

\STATE $\mathcal{R}_{\mathrm{res}}\gets$ product of the unitary groups associated with all remaining blocks
\IF{all remaining blocks are one-dimensional}
    \STATE $\mathcal{S}\gets\{\mathbf v:\,|\Omega_{\mathbf v}|>\epsilon_{\mathrm{amp}}\}$
    \STATE $\mathbf p\gets$ lexicographically first element of $\mathcal{S}$
    \STATE Select a maximal linearly independent set $\{\mathbf v^{(j)}-\mathbf p\}$ in lexicographic order
    \STATE Solve Eq.~\eqref{eq:phase_fixing} for the minimum-norm $\boldsymbol\theta$
    \STATE $\gamma\gets\arg\Omega_{\mathbf p}-\boldsymbol\theta^{\mathsf T}\mathbf p$
    \FOR{$k\gets1$ to $n$}
        \STATE $D_k\gets\operatorname{diag}(1,e^{i\theta_k})$
        \STATE $\Omega\gets\Omega\times_kD_k^{\dagger}$; $U_k\gets U_kD_k$
    \ENDFOR
    \STATE $\Omega\gets e^{-i\gamma}\Omega$; $U_1\gets e^{i\gamma}U_1$
\ENDIF

\RETURN $\Omega,\mathbf{Us},\mathcal{R}_{\mathrm{res}}$
\end{algorithmic}
\end{algorithm}

\section{Conclusion}
\label{sec:conclusion}

In this work, we show that local-unitary equivalence is not merely a tool for classifying quantum entanglement; when incorporated into entanglement-aware circuit synthesis, it can systematically reduce redundant search and identify quantum circuits with lower-cost entangling-gate. In this paper, we proposed an efficient quantum state preparation framework based on LU standard-form normalization. Unlike conventional state preparation methods that synthesize quantum states mainly from their amplitude representations, the proposed method explicitly extracts and exploits entanglement information encoded in the LU equivalence structure of quantum states. Based on this representation, we developed a shortest-path graph search algorithm for synthesizing quantum state preparation circuits with reduced CNOT numbers. Numerical experiments on different small-scale quantum states demonstrate that the proposed approach can significantly reduce the number of CNOT gates compared with state-of-the-art QSP methods. Furthermore, we show that the proposed algorithm achieves the theoretically minimum number of CNOT gates for preparing certain representative states, such as the Dicke state \(\ket{D_1^3}\) and \(\ket{D_1^4}\), under the considered gate model with arbitrary single-qubit operations. This result provides a concrete example showing that the effetiveness of LU-standard-form-based graph-search framework in nontrivial cases.

Future work will focus on improving the scalability and generality of the proposed framework. In particular, we plan to extend the method to broader classes of quantum states, including larger-scale and more structured multipartite states. We will also develop more efficient pruning strategies, heuristic search rules, and symmetry-aware reductions to reduce the computational complexity of the graph-search procedure. In circuit optimization setting, designing principled strategies in window selecting that result in maximum reduction is an important improvement direction. In addition, incorporating hardware constraints, noise models, and native gate sets into the cost function is an important direction toward practical deployment on near-term quantum devices.

\noindent\paragraph{Data and code availability}

Data and code for the work is available upon request from the author (E-mails: zhengqiang@mail.ustc.edu.cn, wangyuanfeng@quantumsc.cn).


\section*{Declarations}
This work was supported by the Guangdong Provincial Quantum Science Strategic Initiative (Nos. GDZX2503001, GDZX2403001, GDZX2503005),   National Natural Science Foundation
of China (No. 62571343), and Shenzhen Science and Technology Program (No. ZDYJ20251211120859002).

The authors declare that they have no conflict of interest.

\bibliography{ref}
\begin{appendix}
\section{Optimum CNOT number for preparing Dicke state $\ket{D_1^n}$} \label{appendix}

\subsection{Problem setting}

Let
\[
\ket{D_1^{n}}=\ket{W_n}
=\frac{1}{\sqrt n}\sum_{j=1}^{n}\ket{e_j},
\]
where $\ket{e_j}$ denotes the computational-basis vector in which qubit $j$ is in state $\ket{1}$ and all other qubits are in state $\ket{0}$.

Let $C_n$ denote the minimum number of CNOT gates required to transform
\[
\ket{0}^{\otimes n}
\longmapsto
\ket{D_1^{n}}.
\]
We use the following assumptions:
\begin{enumerate}
  \item the preparation is exact and deterministic;
  \item arbitrary single-qubit unitaries are free;
  \item no ancillary qubits are available;
  \item no measurement, reset, feed-forward, or postselection is allowed;
  \item the resource being minimized is the total CNOT count, not the circuit depth.
\end{enumerate}

Under these assumptions, two lower bounds are useful:
\[
C_n\geq n-1
\]
and, for $n\geq 3$,
\[
C_n\geq
\left\lceil\frac{15n-3}{14}\right\rceil.
\]

\subsection{Elementary lower bound: $C_n\geq n-1$}

\subsubsection{Entanglement across every nontrivial bipartition}

Partition the qubits into two nonempty sets $A$ and $B$, with
\[
|A|=k,
\qquad
|B|=n-k,
\qquad
1\leq k\leq n-1.
\]
The state can be decomposed as
\begin{equation}
\ket{W_n}
=
\sqrt{\frac{k}{n}}\,
\ket{W_k}_A\ket{0}^{\otimes(n-k)}_B
+
\sqrt{\frac{n-k}{n}}\,
\ket{0}^{\otimes k}_A\ket{W_{n-k}}_B.
\label{eq:schmidt-decomposition}
\end{equation}
The two states appearing on subsystem $A$ are orthogonal, and the two states appearing on subsystem $B$ are also orthogonal. Equation~\eqref{eq:schmidt-decomposition} is therefore a Schmidt decomposition with two nonzero Schmidt coefficients. Hence the Schmidt rank of $\ket{W_n}$ across every nontrivial bipartition is two.

Consequently, $\ket{W_n}$ is entangled across every nontrivial cut $A|B$.

\subsubsection{CNOT interaction graph}

Associate an interaction graph $G$ with the preparation circuit:
\begin{itemize}
  \item each qubit is a vertex;
  \item each CNOT acting on a pair of qubits contributes an edge between the corresponding vertices.
\end{itemize}
Repeated CNOTs between the same pair may be viewed as parallel edges, but the underlying simple graph is sufficient for the present argument.

Suppose the graph were disconnected. Then there would be a nontrivial partition $A|B$ such that no CNOT acts across this cut. All one-qubit gates are local with respect to the cut, and all CNOT gates act entirely inside either $A$ or $B$. Since the input is a product state across $A|B$, the output must remain a product state across the same cut. This contradicts the entanglement property derived above.

Therefore, the interaction graph must be connected. Every connected graph on $n$ vertices contains at least $n-1$ edges. Since every CNOT contributes at most one edge,
\begin{theorem}[Connectivity lower bound]
For exact preparation of $\ket{D_1^{n}}$ from a product state using arbitrary one-qubit gates and two-qubit gates,
\[
C_n\geq n-1.
\]
\end{theorem}

This argument does not use any special algebraic property of CNOT; it applies to arbitrary two-qubit entangling gates.

\subsection{A stronger CNOT-specific lower bound}

The connectivity proof does not use the structure of CNOT. A stronger result follows because CNOT is locally equivalent to a diagonal two-qubit gate and because the $W$ state has entangled two-qubit marginals for every pair of qubits.

\begin{theorem}\label{thm:d32}
Assuming arbitrary single-qubit gates are free and no ancillary qubits, the number of CNOT gate required for preparing $\ket{D_1^n}$ state is at least $C_n\ge \lceil \frac{15n-3}{14}\rceil$ for $n\ge 3$.
\end{theorem}
The theorem \ref{thm:d32} is proved for all $W$-like state in the supplemental material of \cite{huang2023quantum}.

The CNOT-specific bounds give the following values for several small system sizes:
\begin{center}
\begin{tabular}{c@{\qquad}c@{\qquad}c}
\toprule
$n$ & $n-1$ & $\left\lceil(15n-3)/14\right\rceil$\\
\midrule
3  & 2 & 3\\
4  & 3 & 5\\
5  & 4 & 6\\
6  & 5 & 7\\
10 & 9 & 11\\
\bottomrule
\end{tabular}
\end{center}
For completeness,
\[
C_1=0,
\qquad
C_2=1,
\]
and the stronger formula is stated only for $n\geq 3$.

Our experimental results for $\ket{D_1^3}$ and $\ket{D_1^4}$ exactly achieve this lower bound. 
It is worth emphasizing that, to the best of our knowledge, existing methods have not yet reached this optimal bound. This shows that our algorithm marks a significant milestone in optimizing two-qubit gate resources for quantum state preparation.
\end{appendix}

\end{document}